\documentclass[12pt,letterpaper]{article}
\usepackage[margin=1in]{geometry}
\usepackage[T1]{fontenc}
\usepackage{amsmath,amssymb,bm}
\usepackage{graphicx,booktabs,float,placeins}
\usepackage[dvipsnames]{xcolor}
\usepackage[numbers,sort&compress,super]{natbib}
\usepackage[colorlinks=true,linkcolor=blue,citecolor=blue,urlcolor=blue]{hyperref}
\newcommand{\avg}[1]{\langle #1\rangle}
\newcommand{\Dsp}{\text{\DJ}}
\newcommand{\skw}{\tilde{\mu}_3}

\hypersetup{pdftitle={Shape Matters: Effects of Molecular Weight Distribution on Phase Selection in Disperse Diblock Copolymers},pdfauthor={Chi To Lai, Desiree Ayesha Harrison, An-Chang Shi}}
\begin{document}

\begin{center}
{\LARGE\bfseries Shape Matters: Effects of Molecular Weight Distribution on Phase Selection in Disperse Diblock Copolymers\par}
\vspace{0.5em}
{\large Chi To Lai, Desiree Ayesha Harrison, and An-Chang Shi$^{*}$\par}
\vspace{0.5em}
{\small Department of Physics and Astronomy, McMaster University, 1280 Main Street West, Hamilton, Ontario L8S 4M1, Canada\par
$^{*}$E-mail: shi@mcmaster.ca\par}
\end{center}

\begin{abstract}
\noindent
The dispersity index $\Dsp$ measures the breadth of a molecular weight distribution (MWD), but distributions of similar breadth can differ markedly in their shapes. We use self-consistent field theory to examine how the shape of the A-block length distribution affects the relative stability of spherical packing phases in AB diblock copolymers. Starting from a four-species model of the Schulz--Zimm distribution for the core-forming A blocks, we vary the number fraction and block length of each species. We predict that the stable regions of the Laves C14 and C15 phases disappear from the phase diagram when the longest species, only 0.5\% of the chains, is removed from the distribution, whereas their stable regions expand when the shortest species is removed, although both changes reduce the A-block dispersity index. Across four population scans, the skewness of the number distribution tracks the occurrence of the Laves phases more consistently than the dispersity index. The spatial distributions of the chains and the variation in domain volumes suggest that long A blocks help accommodate unequal core volumes, whereas chains with short A blocks occupy interstitial regions of the matrix. These results suggest that controlling the populations at the two ends of the block-length distribution can guide the selection of complex spherical packings.
\end{abstract}


\section{Introduction}

Block copolymers (BCPs) are known to self-assemble into a rich variety of ordered nanostructures, including lamellae (LAM), double gyroid (DGY), hexagonally packed cylinders (HEX), and a family of spherical packing phases, with characteristic periods of $10$--$100$~nm.\cite{Bates1999PT,Bates2017Macro,Shi2021JPCM} The packing of spherical domains is of particular interest because these ``mesoatoms'' can crystallize into structures mimicking metallic alloys. The simplest spherical packings include body-centered cubic (BCC), face-centered cubic (FCC) and hexagonal close-packed (HCP) lattices, where the two close-packed structures (FCC and HCP) are collectively denoted as Scp. More complex structures include the Frank--Kasper (FK) phases $\sigma$ and A15, the Laves phases C14 and C15, as well as dodecagonal quasicrystals. Examples of these complex structures have been reported in neat diblock copolymer melts,\cite{Lee2010Science,Schulze2017PRL,Gillard2016PNAS,Bates2019PNAS,Jeon2019MRC} in blends of BCPs with homopolymers,\cite{Mueller2020MacroLett,Cheong2020PNAS,XieShi2021Giant} in binary blends of AB diblock copolymers (AB/AB blends),\cite{Liu2016MacroLett,Lindsay2020MacroLett,Lindsay2021Macro,XieLiShi2021MTS} and in discrete, nearly monodisperse block co-oligomers.\cite{Sun2020ACSCentSci} The stability of these complex packings results from a competition between the interfacial energy, which favors spherical domains, and the entropic penalty of filling space uniformly with stretched chains, which favors polyhedral Voronoi cells of similar volume.\cite{Grason2006PhysRep,Reddy2018PNAS,Dorfman2021Macro,XieShi2023Langmuir} In monodisperse AB diblock copolymers, conformational asymmetry between the blocks, quantified by the ratio of their Kuhn lengths $\varepsilon=b_\mathrm{A}/b_\mathrm{B}$, is the principal molecular parameter regulating this competition: self-consistent field theory (SCFT) predicts the $\sigma$ phase for $\varepsilon\gtrsim1.5$,\cite{Xie2014MacroLett} in qualitative agreement with experiments.\cite{Schulze2017PRL}

Most synthetic polymers are disperse, consisting of chains of different lengths. The effect of chain-length dispersity on BCP self-assembly has been studied extensively.\cite{Lynd2008PPS,Gentekos2019NRM} Dispersity of one block shifts the order--disorder and order--order transitions, increases the domain spacing, and can induce macrophase separation.\cite{LyndHillmyer2005Macro,Lynd2007JPSB,LyndHillmyer2007Macro,Cooke2006Macro,Matsen2006EPJE,Matsen2007PRL,Beardsley2008EPJE,Sides2004JCP,Fredrickson2003Macro} Recently, we showed that A-block dispersity can also alleviate packing frustration, stabilizing the FK $\sigma$ phase in diblock copolymers with small conformational asymmetry ($\varepsilon=1.32$), and the A15, C14, and C15 phases at larger conformational asymmetry ($\varepsilon=2$).\cite{LaiShi2025MCP} The mechanism is closely related to that identified in binary AB/AB blends.\cite{Liu2016MacroLett,Kim2018PNAS,XieLiShi2021MTS} Chains of different lengths segregate both between domains, which allows domains of different sizes to form, and within domains, which favors non-spherical domain shapes.\cite{LaiShi2025MCP}

Most theoretical and experimental studies characterize disperse polymers by the dispersity index $\Dsp=M_\mathrm{w}/M_\mathrm{n}$, where $M_\mathrm{n}$ and $M_\mathrm{w}$ are the number-average and weight-average molecular weights, respectively. The dispersity index measures the breadth of the MWD and depends only on the first two moments of the number distribution. Higher-order moments provide additional information about the shape of the MWD. In particular, the skewness and kurtosis are the third and fourth standardized central moments, respectively. Experimentally, polymerization techniques offer control over the entire shape of the MWD, including its skewness and the number of distinct peaks.\cite{Gentekos2019NRM,Walsh2020NatCommun,Zhang2020JACS} Using temporally controlled initiation in anionic polymerization, Fors and co-workers prepared polystyrene (PS) blocks with nearly identical $\Dsp$ but opposite skew. They showed that the MWD shape alters the domain spacing of PS-\emph{b}-PMMA thin films\cite{Gentekos2018JACS} and the morphology of PS-\emph{b}-P2VP melts.\cite{Gentekos2018MacroLett} Dong and co-workers used discrete oligomers to quantify how chain-length heterogeneity affects BCP self-assembly.\cite{Sun2020Giant,LaiShi2021Giant,Sun2020ACSCentSci,Li2025Macro} Lamers \emph{et al.} examined when a mixture of discrete co-oligomers behaves like a disperse sample.\cite{Lamers2022JPS} These studies provide clear evidence that $\Dsp$ alone cannot predict phase behavior. It remains unclear which features of the distribution favor one complex spherical packing over another.

Our earlier Gaussian-chain calculations showed how segregation of chains within and between domains stabilizes FK phases.\cite{LaiShi2025MCP} Here we investigate which parts of the core-block length distribution control the choice of lattice. We use a freely jointed chain model to vary the abundance and A-block length of each of four species. We first remove chains from opposite ends of the distribution. Both changes narrow the distribution, yet they have opposite effects on the stability of the Laves phases. We then follow four paths along which the relative populations change continuously. These paths allow us to compare the dispersity index and skewness as indicators of Laves-phase formation and to relate the observed phase sequences to the locations of chains of different lengths within the unit cell.

\section{Theoretical Framework}

\subsection{Model}
We consider an incompressible melt of AB diblock copolymers in a volume $V$. The copolymers consist of $M$ species, labeled by $c$, with number fractions $P_c$ ($\sum_c P_c=1$). A molecule of species $c$ has an A block of $N_{\mathrm{A},c}$ segments and a B block of $N_{\mathrm{B},c}$ segments, $N_c=N_{\mathrm{A},c}+N_{\mathrm{B},c}$. Averages over the distribution are denoted $\avg{x_c}=\sum_c x_cP_c$. We restrict the current study to a model where only the A blocks, which form the minority (core) domains in the spherical phases, are disperse, and the B blocks have a common length $N_\mathrm{B}$. We write $N_{\mathrm{A},c}=\lambda_c\avg{N_{\mathrm{A},c}}$, where $\lambda_c$ is the relative A-block length. The A-monomer volume fraction is $f=v_\mathrm{A}\avg{N_{\mathrm{A},c}}/(v_\mathrm{A}\avg{N_{\mathrm{A},c}}+v_\mathrm{B}N_\mathrm{B})$, where $v_\alpha$ is the volume of an $\alpha$ segment.

The polymers are modeled as discrete freely jointed chains (FJCs) with a finite-range interaction between unlike segments;\cite{Matsen2012Macro,Park2019JCP} the corresponding continuous Gaussian-chain theory for disperse diblock copolymers is given in our previous work.\cite{LaiShi2025MCP} Each chain is a sequence of segments joined by rigid bonds. The bonds can rotate freely and have length $b_\mathrm{AA}$, $b_\mathrm{AB}$, or $b_\mathrm{BB}$. The finite chain extensibility and the finite interaction range make this model suitable for the short chains considered here, and they avoid the unphysical behavior of the contact interaction at strong segregation.\cite{Matsen2012Macro} Within the mean-field approximation, the scaled free energy density is given by
\begin{equation}
\begin{aligned}\frac{v_0\beta F}{V}&=\frac{1}{V}\int\! d\mathbf r\Big\{\chi\!\int\! d\mathbf r'\,\phi_\mathrm{A}(\mathbf r)u(|\mathbf r-\mathbf r'|)\phi_\mathrm{B}(\mathbf r')\\ &\quad -\sum_\alpha\omega_\alpha(\mathbf r)\phi_\alpha(\mathbf r)-\xi(\mathbf r)\big[1-\phi_\mathrm{A}(\mathbf r)-\phi_\mathrm{B}(\mathbf r)\big]\Big\} -\sum_c\frac{v_0P_c}{\avg{v_c}}\ln Q_c ,\end{aligned}
\label{eq:F}
\end{equation}
where $\beta=1/(k_\mathrm{B}T)$, $v_0$ is a reference volume, $\phi_\alpha$ and $\omega_\alpha$ are the local volume fraction and the conjugate field of $\alpha$ segments, $\xi$ enforces incompressibility, $\avg{v_c}=\sum_cP_c(v_\mathrm{A}N_{\mathrm{A},c}+v_\mathrm{B}N_{\mathrm{B},c})$, and $Q_c$ is the single-chain partition function of species $c$. The normalized Gaussian interaction $u(r)=[3/(2\pi\ell^2)]^{3/2}\exp[-3r^2/(2\ell^2)]$ has root-mean-square range $\ell$ and approaches a contact interaction as $\ell\to0$. The propagators obey the recursion relation
\begin{equation}
q_c(\mathbf r,s+1)=e^{-\psi_c(\mathbf r,s+1)}\int d\mathbf r'\,g\big(|\mathbf r-\mathbf r'|;b_c(s)\big)\,q_c(\mathbf r',s),\qquad g(r;b)=\frac{\delta(r-b)}{4\pi b^2},
\label{eq:prop}
\end{equation}
with $q_c(\mathbf r,1)=e^{-\psi_c(\mathbf r,1)}$ and $\psi_c(\mathbf r,s)=(v_\alpha/v_0)\,\omega_\alpha(\mathbf r)$ when segment $s$ is of type $\alpha$. A similar recursion, started from the B end, defines $q_c^\dagger$. The partition function is $Q_c=V^{-1}\int d\mathbf r\,q_c(\mathbf r,N_c)$. The local segment volume fractions are obtained from
\begin{equation}
\phi_\alpha(\mathbf r)=\sum_c\frac{P_c}{\avg{v_c}}\frac{v_\alpha}{Q_c}\, e^{(v_\alpha/v_0)\omega_\alpha(\mathbf r)}\sum_{s\in\mathcal S_{\alpha,c}}q_c(\mathbf r,s)\,q_c^\dagger(\mathbf r,N_c-s+1),
\label{eq:phi}
\end{equation}
where $\mathcal S_{\alpha,c}$ is the set of $\alpha$ segments of species $c$. The fields satisfy $\omega_\mathrm{A}=\chi\,u*\phi_\mathrm{B}+\xi$ and $\omega_\mathrm{B}=\chi\,u*\phi_\mathrm{A}+\xi$, where $*$ denotes a convolution.
In the population and block-length scans we set $\varepsilon=b_\mathrm{AA}/b_\mathrm{BB}=2$. We take $b_\mathrm{AB}=b_\mathrm{AA}$, $\ell=b_\mathrm{AA}$, and $v_\mathrm{A}=v_\mathrm{B}=v_0$. Unlike the Gaussian model, the FJC phase behavior depends on $\chi$ and $N$ separately rather than only on their product $\chi N$. For a given distribution, we tune $f$ by changing $N_\mathrm{B}$.

The SCFT equations are solved within one unit cell of each candidate structure. We evaluate the bond convolution (Eq.~\ref{eq:prop}) in Fourier space and use variable-cell Anderson mixing,\cite{Arora2017JCP} extended to disperse systems as described in ref~\citenum{LaiShi2025MCP}. The unit-cell parameters are optimized simultaneously with the fields. For FJCs, the Fourier coefficients of the propagators needed for the stress are obtained at no extra cost from the convolution step. Iterations are stopped when the change in free energy density over three consecutive iterations falls below $10^{-7}$ and the residual error falls below $10^{-5}$. The candidate structures used in our study are LAM, DGY, HEX, BCC, FCC, HCP, A15, $\sigma$, C14, and C15. In many cases, we group FCC and HCP as Scp in the phase diagrams because their free energies differ by only $\sim10^{-5}k_\mathrm{B}T$ per chain.\cite{Xie2014MacroLett} At selected points, we also considered perforated lamellae and the p$\sigma$, Z, M, and P structures and found that they had higher free energies. Each phase diagram identifies the lowest-free-energy single phase among the candidates at the prescribed parent distribution. We neglect macroscopic phase coexistence accompanied by molecular-weight fractionation. Earlier Gaussian-chain calculations found narrow coexistence regions for narrower distributions.\cite{LaiShi2025MCP,Matsen2007PRL}

\subsection{Characterization of the molecular weight distribution}

Each molecular species requires a pair of chain propagators, so the computational cost increases with the number of species $M$. Our previous study of Gaussian chains\cite{LaiShi2025MCP} showed that the shift in the phase boundaries upon increasing the number of Gauss--Laguerre points from four to eight was smaller than that upon increasing the number from three to four. The stability region of the $\sigma$ phase widened slightly with increasing $M$. Here we use four species to vary the two tails and the two intermediate populations separately. This choice defines a discrete model for the FJC calculations.

\paragraph{Schulz--Zimm distribution.} The continuous Schulz--Zimm (SZ) distribution of relative A-block lengths is
$\mathrm{SZ}(\lambda;k)=k^k\lambda^{k-1}e^{-k\lambda}/\Gamma(k)$, with $\avg\lambda=1$ and $\Dsp(\lambda)=1+1/k$. Integrals over $\lambda$ are evaluated with the $M$-point Gauss--Laguerre quadrature,\cite{Fredrickson2003Macro} $\lambda_c=x_c/k$ and $P_c=\mathrm{SZ}(\lambda_c;k)\,w_c\,e^{x_c}/k$, where $x_c$ and $w_c$ are the nodes and weights of the standard Laguerre rule. We use $M=4$, $k=2$ (nominal $\Dsp=1.5$), and $\avg{N_{\mathrm A,c}}=12$ before discretization of the block lengths. The quadrature gives A-block lengths of approximately 56.370, 27.220, 10.475, and 1.935. For the reference FJC distribution we assign integer lengths $N_{\mathrm A,c}=\{56,27,11,2\}$, with $P_c=\{0.00507,0.1764,0.6240,0.1945\}$ (Table~\ref{tab:dist}). We denote this distribution $P_{\mathrm{SZ},4}(c)$, with $c=0$ for the longest chains and $c=3$ for the shortest. For the most abundant species, the assigned length of 11 differs by one segment from the nearest integer to 10.475. We examine the effect of this choice in Section~\ref{sec:majority}.

\paragraph{Shape descriptors.} We characterize the A-block length distribution by its dispersity index $\Dsp_{\mathrm{A}}$ and its skewness $\skw$,
\begin{equation}
\Dsp_{\mathrm{A}}=\Dsp(N_{\mathrm A,c})=\frac{\avg{N_{\mathrm A,c}^2}}{\avg{N_{\mathrm A,c}}^2},\qquad
\skw=\frac{\avg{(N_{\mathrm A,c}-\avg{N_{\mathrm A,c}})^3}}{\avg{(N_{\mathrm A,c}-\avg{N_{\mathrm A,c}})^2}^{3/2}},
\label{eq:shape}
\end{equation}
both evaluated over the \emph{number} distribution $P_c$. For the assigned lengths, $\Dsp_{\mathrm{A}}=1.46$ and $\skw=1.33$, compared with $1.50$ and $1.41$ for the unrounded quadrature. For equal segment masses and a common B-block length, the whole-chain dispersity index $\Dsp_{\rm chain}$ is given by
\begin{equation}
\Dsp_{\rm chain}=1+(\Dsp_{\mathrm{A}}-1)\left(\frac{\avg{N_{\mathrm A,c}}}{\avg{N_{\mathrm A,c}}+N_\mathrm B}\right)^2.
\end{equation}
For equal segment volumes the ratio in parentheses is $f$. At $N_\mathrm B=34$, the reference distribution has $\Dsp_{\rm chain}\approx1.032$, despite $\Dsp_{\mathrm{A}}\approx1.46$. Thus a narrow whole-chain distribution can conceal substantial core-block heterogeneity. Because B blocks are monodisperse, $\skw$ of the A blocks equals that of the whole chains. When comparing with size-exclusion chromatography data, one must distinguish number weighting from mass weighting, since even the sign of the skewness can depend on this choice.

\paragraph{Replacement distributions.} To vary the shape of the MWD in a controlled manner, we change the number fraction of one species $R$ to a new value $P_R$ and rescale the others so that their relative populations are preserved,
\begin{equation}
\tilde P_{\mathrm{SZ},4}(c;R,P_R)=\begin{cases}P_R, & c=R,\\[2pt] \dfrac{1-P_R}{1-P_{\mathrm{SZ},4}(R)}\,P_{\mathrm{SZ},4}(c), & c\neq R.\end{cases}
\label{eq:replace}
\end{equation}
Setting $P_R=0$ removes species $R$. Removing the longest chains ($R=0$) lowers $\Dsp_{\mathrm{A}}$ to 1.41 and $\skw$ to 0.83. Removing the shortest chains ($R=3$) lowers $\Dsp_{\mathrm{A}}$ to 1.25 but raises $\skw$ to 1.98 (Table~\ref{tab:dist}). Sweeping $P_R$ for each $R$ yields families of distributions in which $\Dsp_{\mathrm{A}}$ and $\skw$ vary in different, and sometimes opposite, directions. These paths allow comparison of their predictive value, but also change the mean length and higher moments.

\begin{table}[t]
\centering
\caption{Discrete A-block length distributions. Number fractions $P_c$ for the species $N_{\mathrm A,c}=\{56,27,11,2\}$, and the resulting mean A-block length, dispersity index, and skewness (eq~\ref{eq:shape}).}
\label{tab:dist}
\setlength{\tabcolsep}{4pt}\begin{tabular}{lccccccc}
\toprule
Distribution & $P_0$ & $P_1$ & $P_2$ & $P_3$ & $\avg{N_{\mathrm A,c}}$ & $\Dsp_{\mathrm{A}}$ & $\skw$\\
\midrule
$P_{\mathrm{SZ},4}(c)$ & 0.00507 & 0.1764 & 0.6240 & 0.1945 & 12.30 & 1.46 & 1.33\\
$\tilde P_{\mathrm{SZ},4}(c;0,0)$ (longest removed) & 0 & 0.1773 & 0.6271 & 0.1955 & 12.08 & 1.41 & 0.83\\
$\tilde P_{\mathrm{SZ},4}(c;3,0)$ (shortest removed) & 0.00629 & 0.2190 & 0.7747 & 0 & 14.79 & 1.25 & 1.98\\
\bottomrule
\end{tabular}
\end{table}

\section{Results and Discussion}

\subsection{Reference phase behavior}

\begin{figure}[t]
\centering
\includegraphics[width=\textwidth]{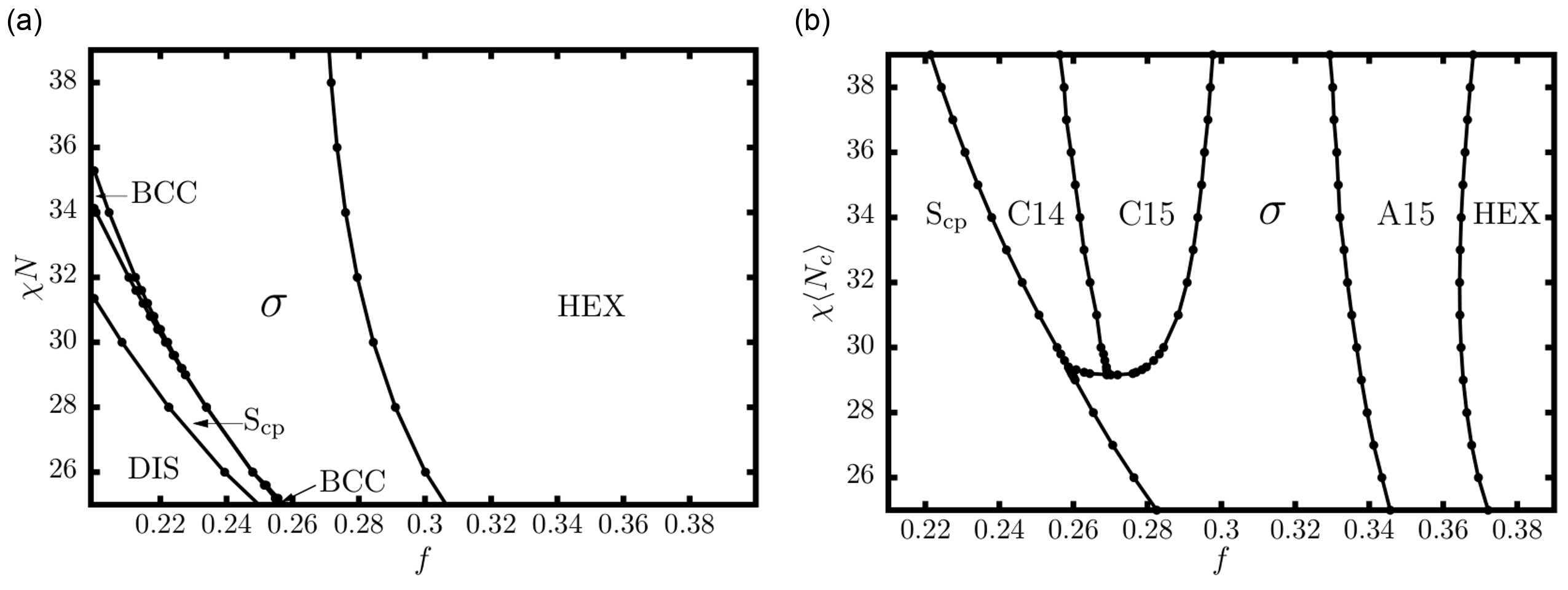}
\caption{Phase diagrams of freely jointed diblock copolymers with $\varepsilon=2$. (a) Monodisperse chains with $N_\mathrm A=12$, as a function of $f$ and $\chi N$. (b) Disperse A blocks with $P_c=P_{\mathrm{SZ},4}(c)$ (Table~\ref{tab:dist}), as a function of $f$ and $\chi\avg{N_c}$. In both cases, $f$ is varied through the B-block length.}
\label{fig:fjcref}
\end{figure}

We first establish the reference phase behavior in the sphere-forming regime. Figure~\ref{fig:fjcref}a shows the phase diagram of monodisperse FJCs with $N_\mathrm A=12$ and $\varepsilon=2$. As $f$ decreases, the phase transition sequence HEX$\to\sigma\to$BCC$\to$Scp$\to$DIS (disordered phase) (or HEX$\to\sigma\to$Scp at lower $\chi N$) is the same as for Gaussian chains.\cite{Xie2014MacroLett} The BCC window, however, is narrower and the $\sigma$ window wider. This difference is consistent with the observation that complex phases appear at a lower conformational asymmetry for FJCs: at $f=0.25$ and $\chi N=30$, the $\sigma$ phase becomes more stable than BCC at $\varepsilon\approx1.5$ for FJCs, compared with $\varepsilon\approx1.8$ for Gaussian chains (Figure~S1). At the same nominal segregation strength, the FJC model with finite-range interactions exhibits a broader A/B interface than the Gaussian model (Figure~S2). This difference may contribute to the shift in phase stability.

When the A blocks follow the four-species SZ distribution $P_{\mathrm{SZ},4}(c)$, the region of spherical phases widens, and the A15, C14, and C15 phases become stable in addition to $\sigma$ (Figure~\ref{fig:fjcref}b). With decreasing $f$, the phase transition sequence is HEX$\to$A15$\to\sigma\to$C15$\to$C14$\to$Scp for $\chi\avg{N_c}\gtrsim29$. At lower segregation, $\sigma$ transforms directly into Scp. The same set of FK phases is found for disperse Gaussian chains at $\varepsilon=2$ and $\Dsp_{\mathrm{A}}=1.5$.\cite{LaiShi2025MCP}

\begin{figure}[t]
\centering
\includegraphics[width=0.9\textwidth]{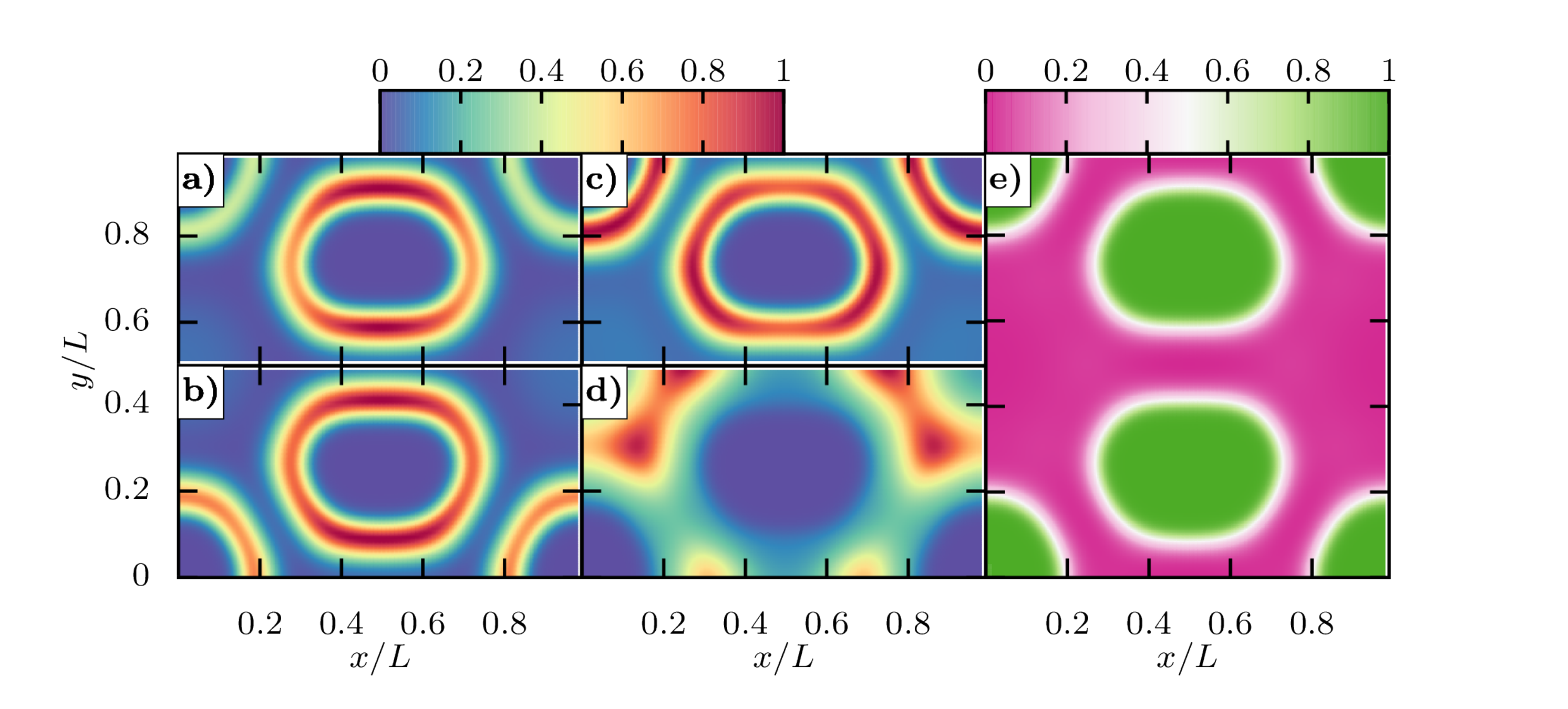}
\caption{Normalized junction distributions in the A15 phase for species with A-block length (a) $N_{\mathrm A,0}=56$, (b) $N_{\mathrm A,1}=27$, (c) $N_{\mathrm A,2}=11$, and (d) $N_{\mathrm A,3}=2$, on the $z=0$ plane of the cubic unit cell; (e) total A volume fraction $\phi_\mathrm A$. Parameters: $\varepsilon=2$, $P_c=P_{\mathrm{SZ},4}(c)$, $f=0.35$, $\chi\avg{N_c}=30$. }
\label{fig:junctA15}
\end{figure}

The spatial distribution of the different species reveals the same segregation mechanisms identified for Gaussian chains.\cite{LaiShi2025MCP} Because a discrete chain has no junction point, we use the average of the volume fractions of the two segments flanking the A--B bond as a proxy for the junction density of species $c$. Figure~\ref{fig:junctA15} shows this quantity in the A15 phase at $f=0.35$ and $\chi\avg{N_c}=30$. The junctions of the shortest species ($N_\mathrm A=2$) are dislodged from the interface and accumulate at the interstitial sites of the B matrix (panel d). Chains with $N_\mathrm A=11$ prefer the more strongly curved parts of the interface. The two longest species concentrate at the flatter parts of the interface and in the larger, more polyhedral domains. The longest chains thus segregate between domains, and all species segregate within domains, as also found in binary AB/AB blends.\cite{Liu2016MacroLett,XieLiShi2021MTS}

\subsection{Dispersity index versus skewness}

\begin{figure}[t]
\centering
\includegraphics[width=\textwidth]{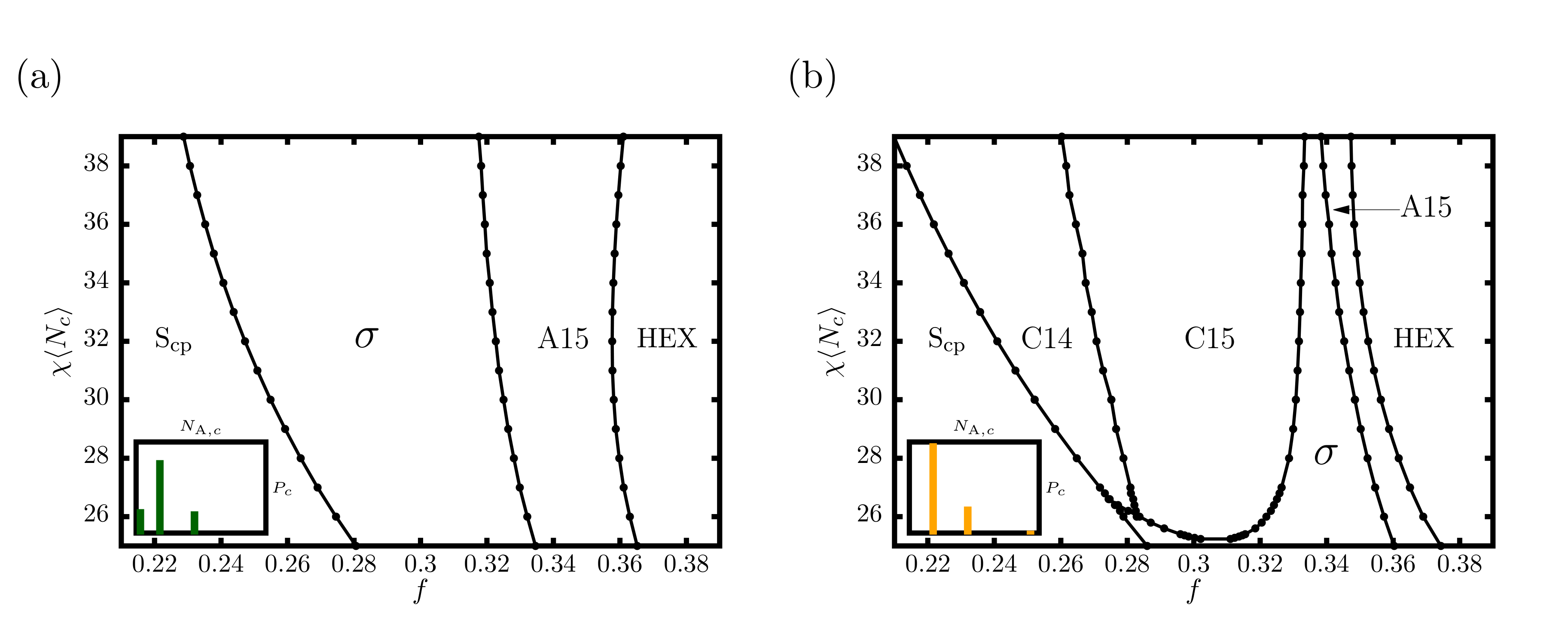}
\caption{Phase diagrams for $\varepsilon=2$ with A-block distributions (a) $\tilde P_{\mathrm{SZ},4}(c;0,0)$ (longest chains removed; $\Dsp_{\mathrm{A}}=1.41$, $\skw=0.83$) and (b) $\tilde P_{\mathrm{SZ},4}(c;3,0)$ (shortest chains removed; $\Dsp_{\mathrm{A}}=1.25$, $\skw=1.98$). Insets: the corresponding distributions. }
\label{fig:tails}
\end{figure}

\paragraph{Removing the tails of the distribution.} Removing species from the tails of the distribution changes the MWD shape substantially (Table~\ref{tab:dist}). Figure~\ref{fig:tails}a shows the phase diagram after the longest chains are removed, $\tilde P_{\mathrm{SZ},4}(c;0,0)$. The C14 and C15 phases disappear entirely and are replaced by the $\sigma$ phase. This removal affects only 0.5\% of the chains (about 1.0\% of the total polymer volume and 2.31\% of the A-segment volume at $N_\mathrm B=34$ in the reference mixture), and the populations of the remaining species are almost unchanged (Figure~S3). Even so, it reduces $\skw$ from 1.33 to 0.83 and $\Dsp_{\mathrm{A}}$ only from 1.46 to 1.41. Conversely, removing the shortest chains, which make up about 19\% of the chains, lowers $\Dsp_{\mathrm{A}}$ to 1.25 but raises $\skw$ to 1.98. In this case, the C14 and C15 regions expand at the expense of $\sigma$ and A15 and appear at lower segregation strength (Figure~\ref{fig:tails}b), while the phase transition sequence A15$\to\sigma\to$C15$\to$C14$\to$Scp is preserved. At a given $N_\mathrm B$, the mean chain lengths differ by the difference in mean A-block lengths (2.71 segments between the two tail-removal distributions); the relative difference decreases with increasing $N_\mathrm B$. The contrast is consistent with a strong distribution-shape effect. The lower-dispersity distribution stabilizes the Laves phases more strongly, which shows that $\Dsp_{\mathrm{A}}$ alone cannot rank these distributions.

\begin{figure}[t]
\centering
\includegraphics[width=0.65\textwidth]{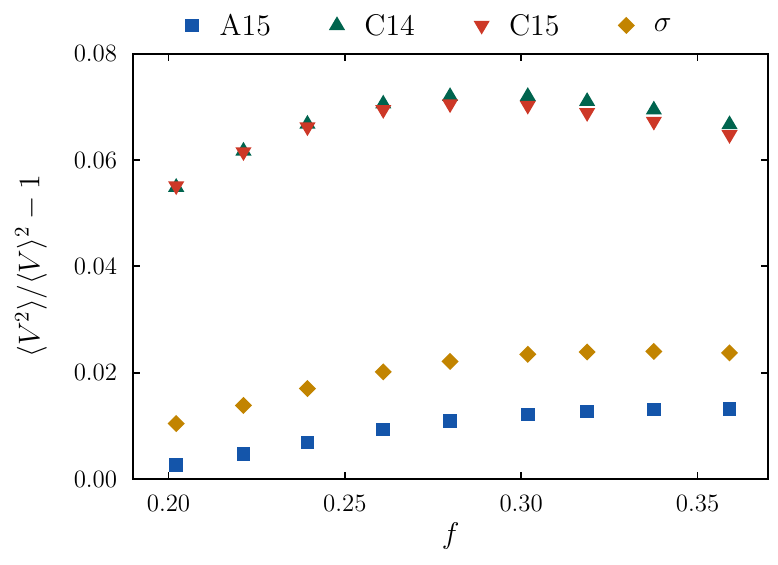}
\caption{Reduced variance of the A-domain volumes, $\avg{V^2}/\avg{V}^2-1$ with $\avg{V^n}=\sum_i V_i^nm_i/\sum_im_i$ and $m_i$ the multiplicity of domain type $i$, for the A15, $\sigma$, C14, and C15 phases ($P_c=P_{\mathrm{SZ},4}(c)$, $\varepsilon=2$, $\chi\avg{N_c}=30$). }
\label{fig:voldisp}
\end{figure}

Why are the longest chains so effective in stabilizing C14 and C15? Among the FK phases considered, the Laves phases have the largest disparity in the volumes of their inequivalent domains. Figure~\ref{fig:voldisp} shows the reduced variance of the domain volumes, $\avg{V^2}/\avg{V}^2-1$. At each of the nine sampled compositions, both Laves phases exhibit greater volume disparity than $\sigma$ and A15. The reduced variance ranges from 0.0549 to 0.0720 for C14 and from 0.0551 to 0.0706 for C15. The corresponding maxima for $\sigma$ and A15 are 0.0240 and 0.0131, respectively. Long A blocks can fill the centers of the larger cores and thereby relieve the stretching of the other chains, much as A homopolymers do in diblock/homopolymer blends.\cite{Mueller2020MacroLett,Cheong2020PNAS,XieShi2021Giant} Preferential partitioning into larger domains is therefore a plausible mechanism for accommodating the size disparity of the Laves phases, as supported indirectly by the junction maps in A15 and the domain-volume statistics.

\begin{figure}[t]
\centering
\includegraphics[width=\textwidth]{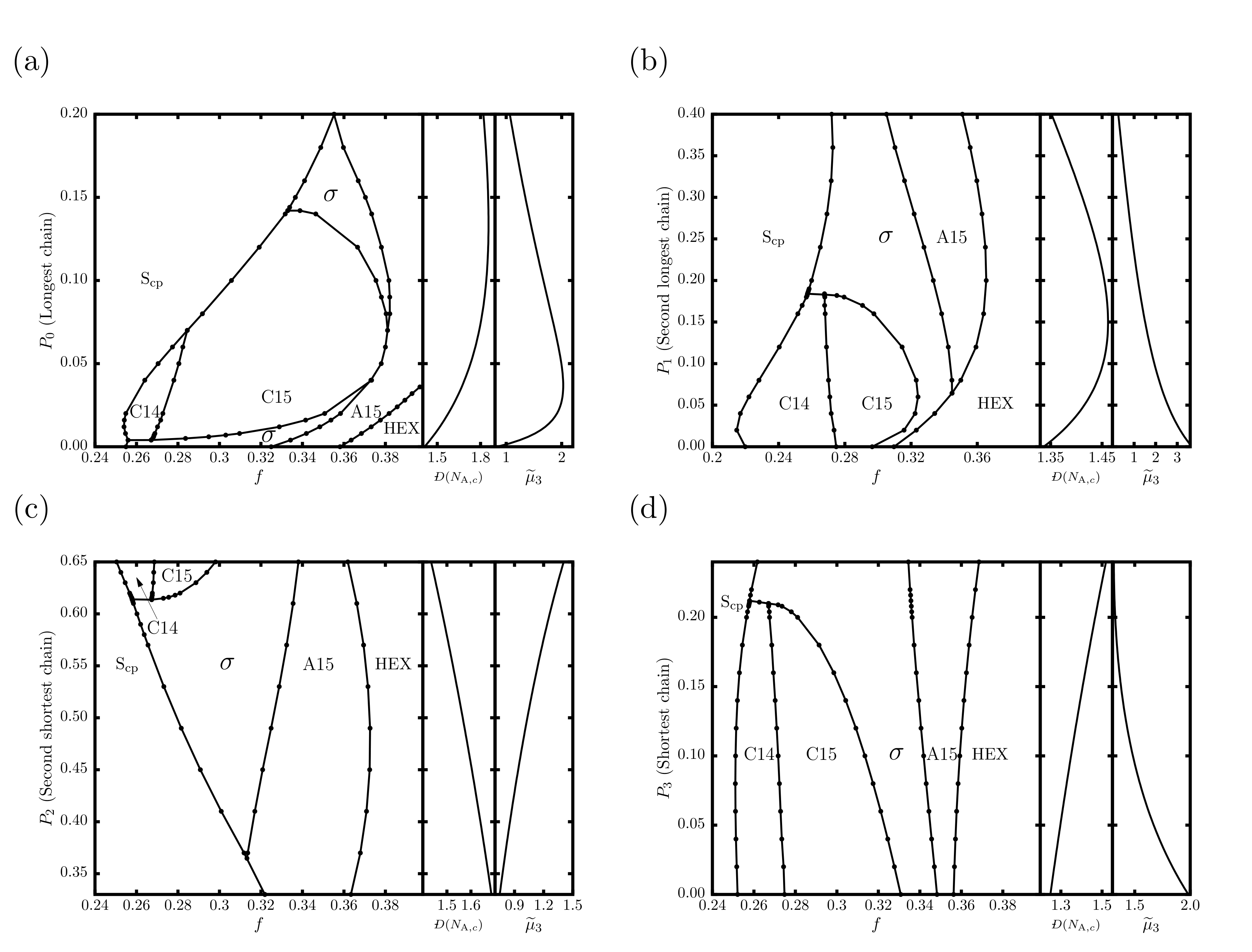}
\caption{Phase diagrams at $\chi\avg{N_c}=30$ and $\varepsilon=2$ as a function of $f$ and the number fraction of (a) the longest ($P_0$), (b) second-longest ($P_1$), (c) second-shortest ($P_2$), and (d) shortest ($P_3$) species, with the remaining species rescaled according to eq~\ref{eq:replace}. Side panels: dispersity index $\Dsp_{\mathrm{A}}$ and skewness $\skw$ along each path. }
\label{fig:Pc}
\end{figure}

\paragraph{Systematic variation of the number fractions.} To compare the predictive value of $\Dsp_{\mathrm{A}}$ and $\skw$, we vary the number fraction $P_R$ of one species at a time using eq~\ref{eq:replace}, with $\chi\avg{N_c}=30$ fixed (Figure~\ref{fig:Pc}). The side panels show how $\Dsp_{\mathrm{A}}$ and $\skw$ change along each path. Several features are observed from these phase diagrams.

(i) \emph{Longest chains, $P_0$} (Figure~\ref{fig:Pc}a). The first narrow C14 and C15 windows appear near $P_0=0.004$, just below the reference value of 0.00507. With increasing $P_0$, the $\sigma$ window closes and the C15 region broadens. Near $P_0=0.07$, C14 disappears and $\sigma$ reappears. C15 persists up to $P_0\approx0.14$. Both $\Dsp_{\mathrm{A}}$ and $\skw$ are non-monotonic along this path. Between $P_0=0.10$ and $0.20$, $\Dsp_{\mathrm{A}}$ changes by less than 2\%, yet the stable phases change. At large $P_0$, an Scp phase appears at $f>0.30$, far outside the narrow Scp window of monodisperse melts at comparable segregation.\cite{Matsen2012Macro}

(ii) \emph{Second-longest chains, $P_1$} (Figure~\ref{fig:Pc}b). C14 and C15 are stable for $P_1\lesssim0.18$ and absent above. Over this path $\Dsp_{\mathrm{A}}$ is non-monotonic and takes similar values on both sides of the threshold: $\Dsp_{\mathrm{A}}=1.34$ at $P_1=0$, where the Laves phases are stable, and $1.35$ at $P_1=0.40$, where they are not. The skewness, in contrast, decreases monotonically from 3.7 to 0.3.

(iii) \emph{Second-shortest chains, $P_2$} (Figure~\ref{fig:Pc}c). C14 and C15 are stable only near the reference value, $P_2\gtrsim0.61$. The $\sigma$ phase disappears for $P_2\lesssim0.37$, where the distribution is nearly flat ($P_1\approx P_2\approx P_3\approx0.3$), and A15 is then the only FK phase.

(iv) \emph{Shortest chains, $P_3$} (Figure~\ref{fig:Pc}d). C14 and C15 are stable for $P_3\lesssim0.21$, and their window shrinks as $P_3$ increases.

\begin{figure}[t]
\centering
\includegraphics[width=0.9\textwidth]{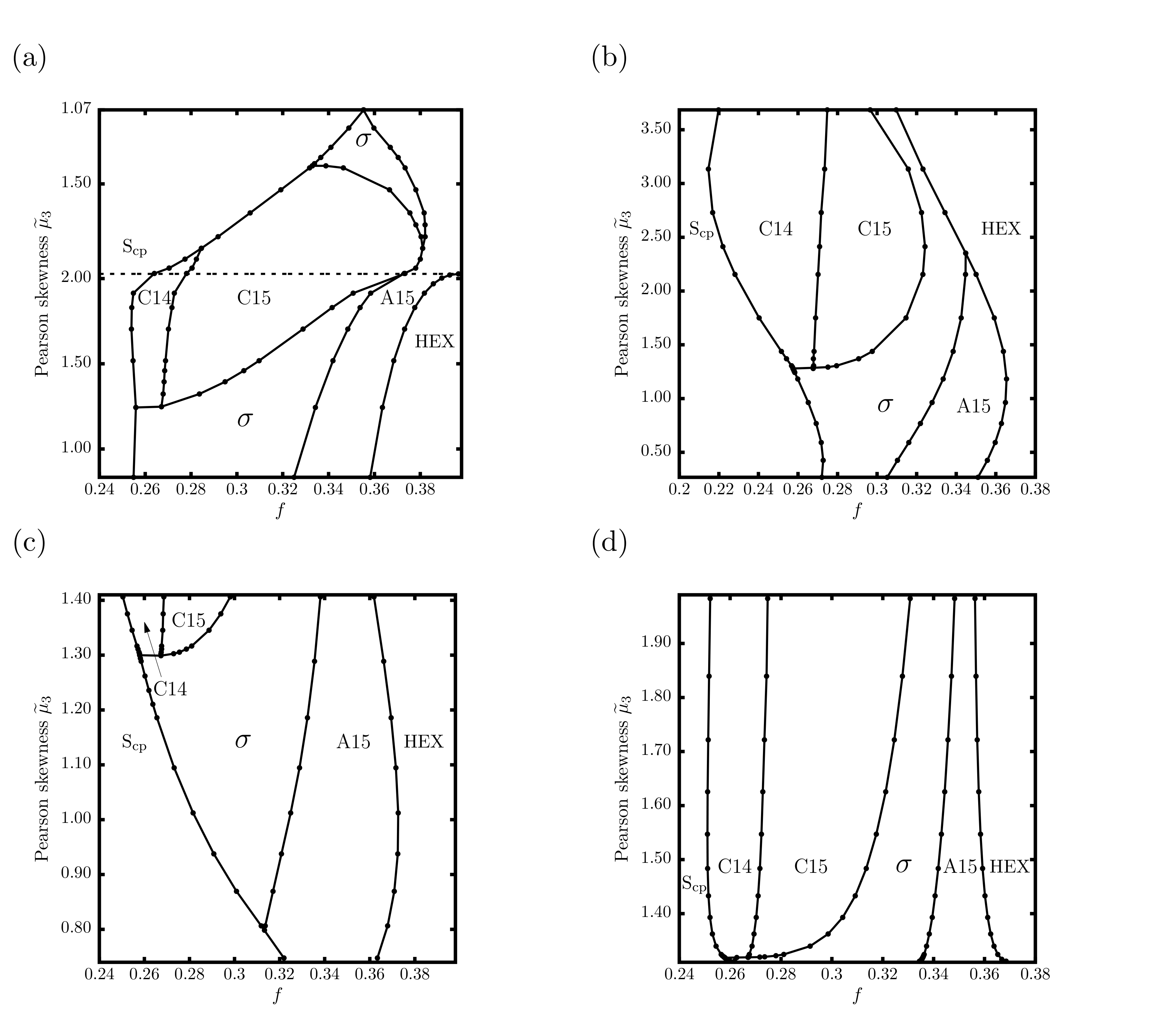}
\caption{The phase diagrams of Figure~\ref{fig:Pc} replotted against the skewness $\skw$ of the A-block distribution. Panels (a)--(d) correspond to variation of $P_0$--$P_3$. In (a), $\skw$ is non-monotonic in $P_0$; it increases with $P_0$ below the dotted line and decreases above it. }
\label{fig:skew}
\end{figure}

Along paths (iii) and (iv), the Laves phases occur when the dispersity index is low and the skewness is high. Path (ii) shows why low $\Dsp_{\mathrm{A}}$ alone cannot explain this trend. Its two endpoints have nearly equal $\Dsp_{\mathrm{A}}$ but differ sharply in skewness and in the presence of Laves phases. Path (i) provides a second comparison at much higher $\Dsp_{\mathrm{A}}$. Increasing $P_0$ from 0.10 to 0.20 changes $\Dsp_{\mathrm{A}}$ from 1.84 to 1.82 and lowers $\skw$ from 1.67 to 1.07. Over this interval C15 disappears. Figure~\ref{fig:skew} shows that the Laves phases favor the high-skewness portion of each path.

\begin{figure}[H]
\centering
\includegraphics[width=\linewidth]{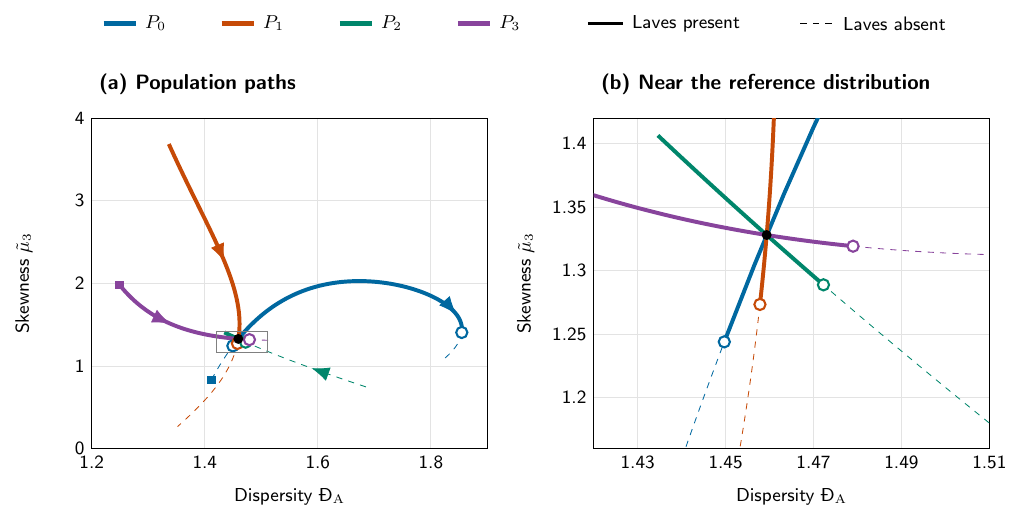}
\caption{(a) Distribution moments along the population paths of Figure~\ref{fig:Pc}. Arrows indicate increasing $P_R$. Solid portions denote populations for which C14 or C15 occurs at some sampled $f$ at $\chi\avg{N_c}=30$ and $\varepsilon=2$. Dashed portions denote their absence. Squares mark removal of the longest (blue) or shortest (purple) species. (b) Enlargement of the boxed region around the reference distribution (black dot). Open circles mark approximate boundaries from Table~\ref{tab:thresh}, using the midpoint 0.185 for $P_1$. The curves describe only the sampled paths.}
\label{fig:paths}
\end{figure}

Figure~\ref{fig:paths} traces the four distributions in the $(\Dsp_{\mathrm{A}},\skw)$ plane. Four of the five boundaries lie close to the reference distribution, with $\skw\approx1.24$--1.32 and $\Dsp_{\mathrm{A}}\approx1.45$--1.48 (Table~\ref{tab:thresh}). Both descriptors cluster here because the paths pass through the same reference point and the boundaries lie nearby. The evidence favoring skewness comes from following the paths away from this point. In particular, the C15 window closes on the high-$P_0$ branch at $\skw\approx1.41$ even though $\Dsp_{\mathrm{A}}$ remains near its maximum.

Near the lower boundary on path (i), increasing $P_0$ from 0.004 to 0.005 changes $\skw$ from 1.24 to 1.32. Thus the graphical resolution alone limits the precision of any inferred threshold. Moreover, $\avg{N_{\mathrm A,c}}$ rises from 12.25 to 18.23 between the two boundaries on this path. Taken together, the four scans suggest that the skewness can serve as an empirical indicator of whether a Laves window occurs over the range of compositions examined. A related effect is observed in binary AB/AB blends, where adding a second diblock with a longer core-forming block can stabilize C14 and C15.\cite{Liu2016MacroLett,Kim2018PNAS,XieLiShi2021MTS}

\clearpage
\begin{table}[H]
\centering
\caption{Distribution moments at the limits of the combined C14/C15 region in Figure~\ref{fig:Pc} ($\chi\avg{N_c}=30$, $\varepsilon=2$). Approximate, path-dependent thresholds $P_R^*$ are read from the phase diagrams; $\Dsp_{\mathrm{A}}$ and $\skw$ are computed from eqs~\ref{eq:shape} and~\ref{eq:replace}.}
\label{tab:thresh}\small\setlength{\tabcolsep}{4pt}
\begin{tabular}{lcccc}
\toprule
Varied species & C14/C15 stable for & $P_R^*$ & $\Dsp_{\mathrm{A}}$ at $P_R^*$ & $\skw$ at $P_R^*$\\
\midrule
longest ($R=0$) & $0.004\lesssim P_0\lesssim0.14$ & 0.004 / 0.14 & 1.45 / 1.85 & 1.24 / 1.41\\
second-longest ($R=1$) & $P_1\lesssim0.18$ & 0.18--0.19 & 1.46 & 1.24--1.30\\
second-shortest ($R=2$) & $P_2\gtrsim0.61$ & 0.61 & 1.47 & 1.29\\
shortest ($R=3$) & $P_3\lesssim0.21$ & 0.21 & 1.48 & 1.32\\
\bottomrule
\end{tabular}
\end{table}

\FloatBarrier
\subsection{Roles of long and short chains}

\begin{figure}[!htbp]
\centering
\includegraphics[width=\textwidth]{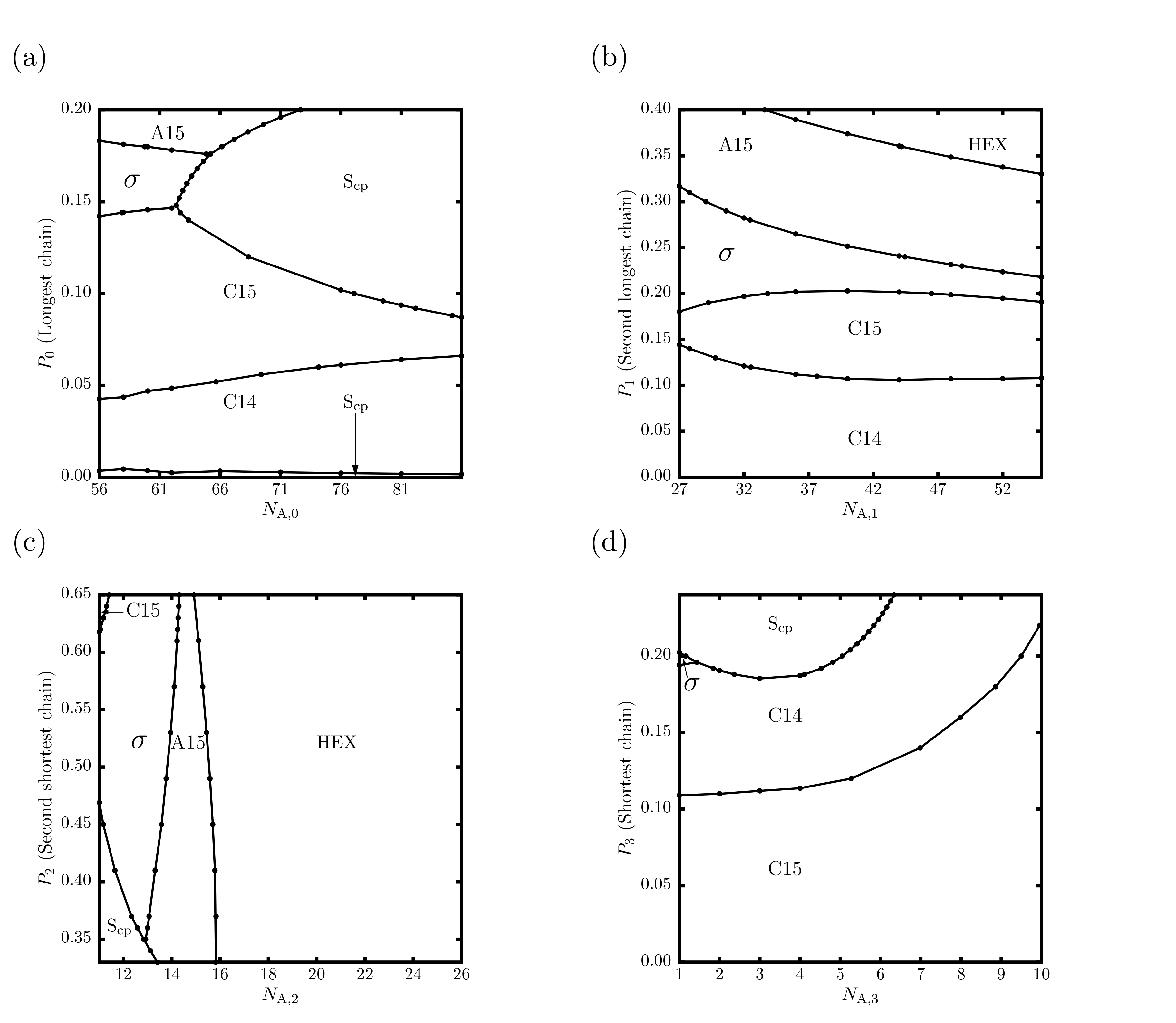}
\caption{Phase diagrams at $\chi\avg{N_c}=30$ and $\varepsilon=2$ as a function of the number fraction $P_R$ and A-block length $N_{\mathrm A,R}$ of (a) the longest ($N_\mathrm B=36$), (b) second-longest ($N_\mathrm B=32$), (c) second-shortest ($N_\mathrm B=32$), and (d) shortest ($N_\mathrm B=36$) species. The other species follow eq~\ref{eq:replace}. }
\label{fig:NAc}
\end{figure}

To clarify the roles of the different species further, we vary the A-block length $N_{\mathrm A,R}$ of one species together with its number fraction, keeping the ordering $N_{\mathrm A,0}>N_{\mathrm A,1}>N_{\mathrm A,2}>N_{\mathrm A,3}$ and $\chi\avg{N_c}=30$ (Figure~\ref{fig:NAc}). For each path, $N_\mathrm B$ is fixed (36 for $R=0,3$ and 32 for $R=1,2$).

\begin{figure}[!htbp]
\centering
\includegraphics[width=0.75\textwidth]{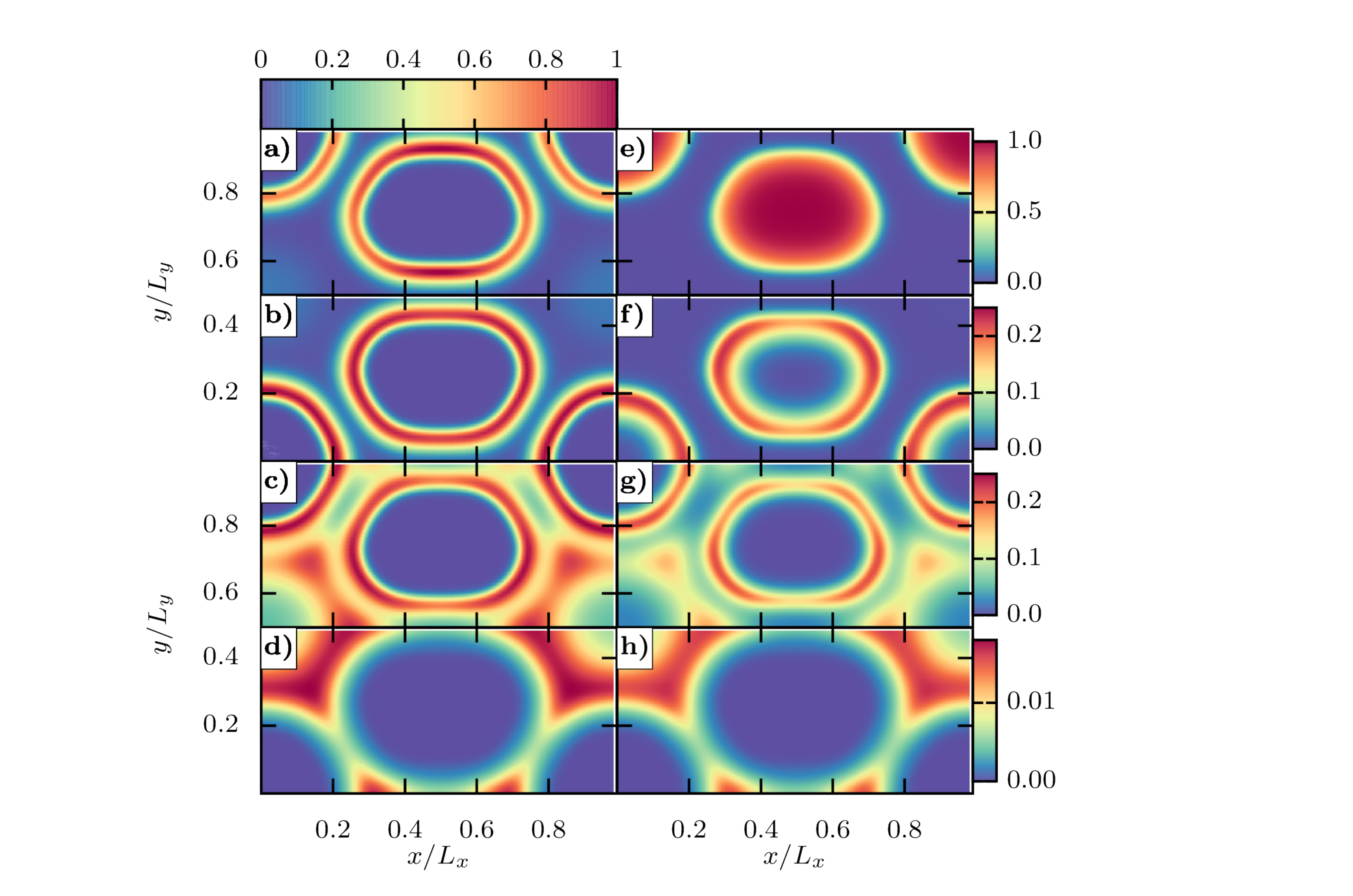}
\caption{(a)--(d) Normalized junction distributions and (e)--(h) A-segment volume fractions $\phi_{\mathrm A,c}$ of species with $N_{\mathrm A,c}=86$, 27, 11, and 2 (top to bottom) in the A15 structure, on the $z=0$ plane, for $\tilde P_{\mathrm{SZ},4}(c;0,0.2)$ with $N_{\mathrm A,0}=86$ and $\varepsilon=2$. The close-packed phase is the equilibrium phase at these parameters (Figure~\ref{fig:NAc}a); A15 is shown for comparison with Figure~\ref{fig:junctA15}. }
\label{fig:junctP0}
\end{figure}

For the longest species with $N_{\mathrm A,0}\lesssim62$ (Figure~\ref{fig:NAc}a), the phase sequence C14$\to$C15$\to\sigma\to$A15 with increasing $P_0$ mirrors the sequence obtained with increasing $f$ in Figures~\ref{fig:fjcref}b and \ref{fig:tails}b. At small $P_0$, the phase behavior is insensitive to $N_{\mathrm A,0}$. For longer chains, a close-packed phase appears for $P_0\gtrsim0.08$ and extends to A volume fractions above 0.4 at sufficiently large $P_0$. The spatial distribution of the species suggests an interpretation of this unexpected result (Figure~\ref{fig:junctP0}). The cores of both types of domains are now filled almost entirely by the longest species, and the second-longest species is confined to the core edges. The inter-domain segregation is much weaker than in Figure~\ref{fig:junctA15}. Moreover, the shortest species is dispersed nearly uniformly throughout the B matrix rather than concentrated at the interstitial sites, and even the second-shortest species is found in the interstices at concentrations comparable to those at the interface. Matrix occupancy may reduce corona stretching and favor close packing.

For the second-longest species (Figure~\ref{fig:NAc}b), all four FK phases can be reached at each sampled $N_{\mathrm A,1}$ by choosing $P_1$. The phase sequence C14$\to$C15$\to\sigma\to$A15 with increasing $P_1$ is again recovered, and the C15/$\sigma$ boundary varies little with $N_{\mathrm A,1}$, whereas the $\sigma$/A15 boundary shifts to lower $P_1$ as this block length increases. When $N_{\mathrm A,1}$ approaches $N_{\mathrm A,0}$ (the largest value considered, $N_{\mathrm A,1}=55$, is one segment shorter than $N_{\mathrm A,0}=56$), the two longest species play interchangeable roles, consistent with their similar spatial distributions in Figure~\ref{fig:junctA15}a,b.

The second-shortest species is the majority species in the reference distribution ($P_2\approx0.62$), so its block length has a pronounced effect on phase behavior (Figure~\ref{fig:NAc}c). For $N_{\mathrm A,2}\gtrsim16$, HEX is stable for all $P_2$. For $N_{\mathrm A,2}\lesssim16$, the phase sequence HEX$\to$A15$\to\sigma$ is found, and further shortening induces $\sigma\to$C15 or $\sigma\to$Scp transitions at larger and smaller $P_2$, respectively. Thus the length of the most abundant A block strongly influences the competition between spheres and cylinders. In Section~\ref{sec:majority}, we examine how a change of a single segment in either of the two intermediate A blocks affects the relative stability of the spherical phases.

Finally, either increasing the fraction $P_3$ of the shortest species or decreasing its length $N_{\mathrm A,3}$ produces the phase sequence C15$\to$C14$\to$Scp (Figure~\ref{fig:NAc}d). Increasing the common B-block length produces the same sequence. All three changes enrich the matrix with dislodged chains. Shorter A blocks are dislodged more easily because they carry fewer unfavorable A contacts into the B matrix. Combining these observations, an increasing abundance of dislodged short chains favors the spherical packings in the order Scp $>$ C14 $>$ C15 $>$ $\sigma$ $>$ A15. When few chains are dislodged, the interstitial regions must instead be filled by chains stretched from the interfaces. The cost of this stretching is measured by the mean stretching moment, which, according to the diblock foam model of Reddy \emph{et al.},\cite{Reddy2018PNAS} ranks the lattices as $I(\mathrm{C15})\gtrsim I(\mathrm{C14})>I(\sigma)>I(\mathrm{A15})>I(\mathrm{BCC})$. This ranking is broadly consistent with the progression among FK phases, but does not reproduce the relative ordering of C14 and C15 and does not include Scp. It also suggests that A15 would give way to BCC at still larger $f$ if spheres remained stable. This picture is consistent with the phase sequence $\sigma\to$A15$\to$BCC predicted for dendron-like AB-type copolymers,\cite{Qiang2020MacroLett} which lack both short ``filler'' chains and long ``core'' chains and do not exhibit C14 or C15.

The two tails influence packing in different regions of the unit cell. Long A blocks can reach the centers of large domains, an advantage for lattices with inequivalent core volumes (Figure~\ref{fig:voldisp}). Chains with very short A blocks can leave the interface and occupy spaces between neighboring domains (Figure~\ref{fig:junctA15}d). The two intermediate species favor different parts of the interface, with the more abundant species concentrated in regions of higher curvature. These distinct roles help explain why narrowing the distribution by removing one tail or the other need not have the same effect on packing.

\FloatBarrier
\subsection{Sensitivity of phase behavior to the discrete representation of the molecular weight distribution}
\label{sec:majority}

In applying the freely jointed chain model to disperse diblock copolymers, we have to assign an integer number of segments to each block. As discussed in Section~2.2, rounding the four quadrature lengths to the nearest integers gives $\{56,27,10,2\}$. This distribution differs from the reference distribution $\{56,27,11,2\}$ by only one segment in the A block of the most abundant species. To what extent does such a small change in block length affect the relative stability of the ordered phases?

The choice of block lengths is also of experimental interest since the synthetic route may restrict the lengths accessible in discrete block copolymers. As a simple model of such a restriction, we assign to each A block the nearest even number of segments, giving $\{56,28,10,2\}$. In the following calculations, the number fractions are kept fixed, $v_\mathrm A=v_\mathrm B$, and $\varepsilon=2$.

\begin{figure}[H]
\centering
\includegraphics[width=\linewidth]{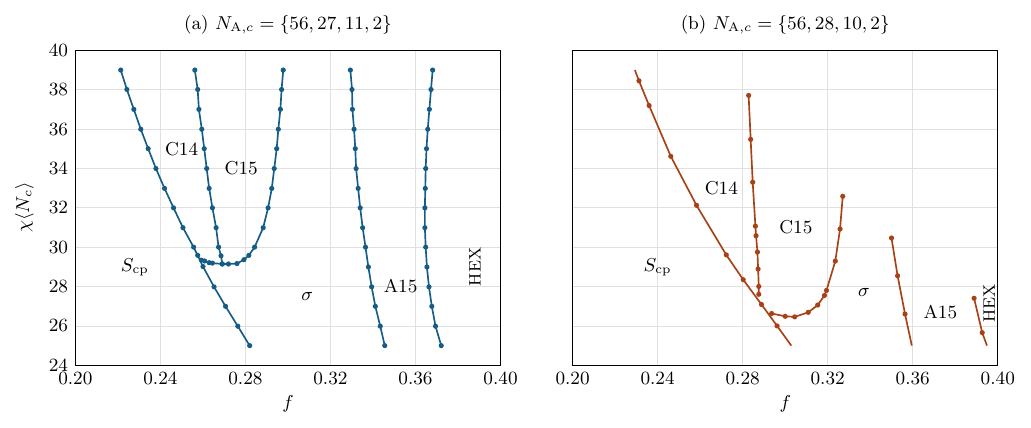}
\caption{Selected phase boundaries for (a) the reference A-block lengths of Figure~\ref{fig:fjcref}b and (b) the nearest even A-block lengths, with the nominal number fractions of Table~\ref{tab:dist}, $\varepsilon=2$, and $v_\mathrm A=v_\mathrm B$. Lines connect points digitized from Figure~\ref{fig:fjcref}b and the nearest-even phase diagram, respectively. Gaps indicate where boundary data are unavailable.}
\label{fig:lengthPD}
\end{figure}

Figure~\ref{fig:lengthPD} compares the phase diagrams for the reference and nearest-even distributions. Of particular interest is the combined stability region of the C14 and C15 phases. At $\chi\avg{N_c}=32$, for example, the Scp--C14 boundary shifts to slightly larger $f$, whereas the shift of the C15--$\sigma$ boundary in the same direction is considerably larger. As a result, the composition interval occupied by the Laves phases widens by approximately 50\%, as estimated from the plotted boundaries. The Laves phases also extend to lower segregation strengths for the nearest-even distribution.

We use Figure~\ref{fig:fjcref}b as the reference throughout. An alternative plot for the same nominal distribution gives essentially the same outer limits of the Laves region but places the C14--C15 boundary at a somewhat larger $f$. We therefore restrict the comparison in Figure~\ref{fig:lengthPD} to the combined stability region of the two Laves phases.

\begin{figure}[H]
\centering
\includegraphics[width=0.82\textwidth]{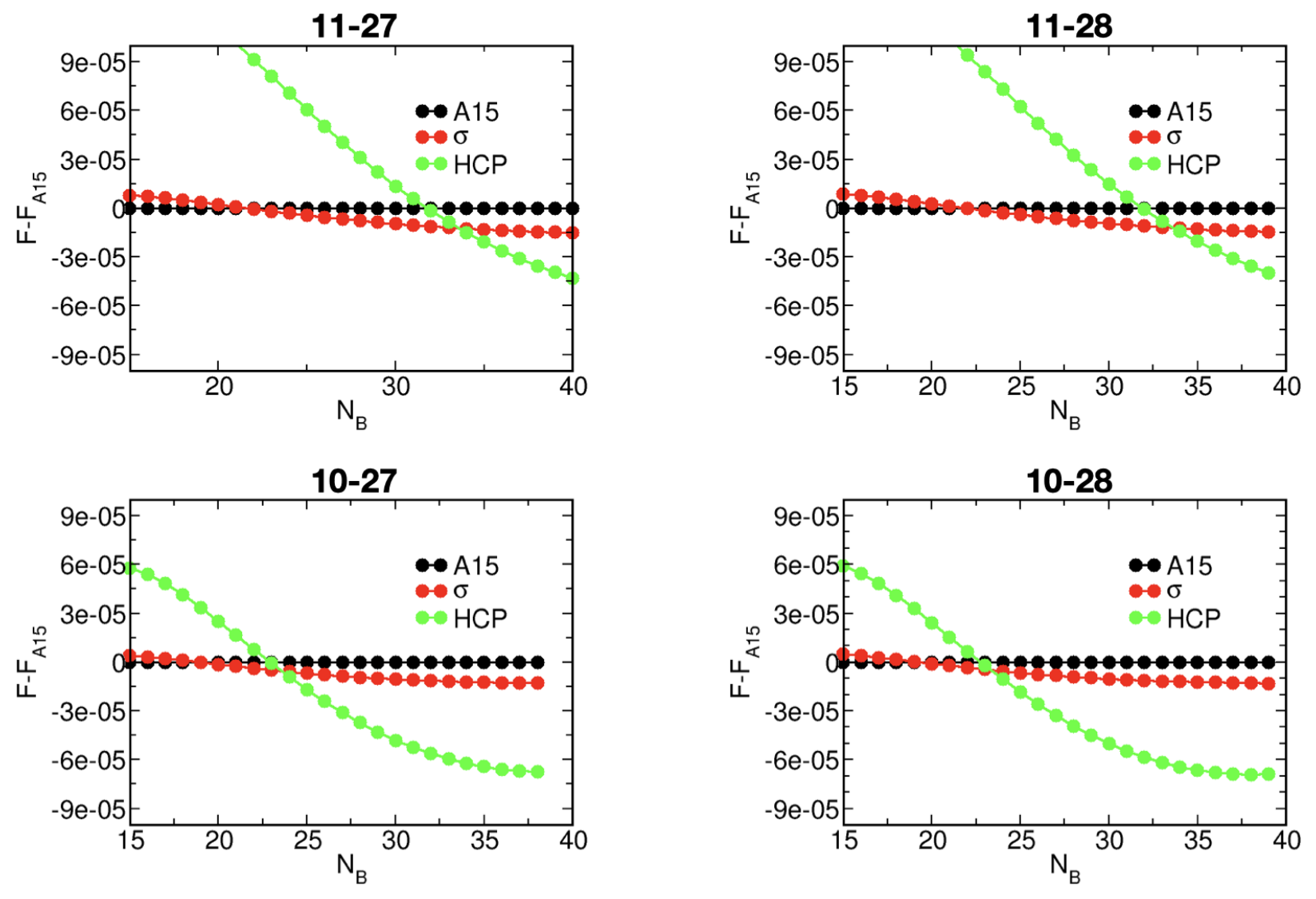}
\caption{Free energies of $\sigma$ (red) and HCP (green) relative to A15 (black) as functions of $N_\mathrm B$ at $\chi=0.6$, $\varepsilon=2$, and $v_\mathrm A=v_\mathrm B$. The panel labels give the A-block lengths of the majority and second-longest species, respectively ($N_{\mathrm A,2}$--$N_{\mathrm A,1}$). The two other lengths, $N_{\mathrm A,0}=56$ and $N_{\mathrm A,3}=2$, and the number fractions are held fixed. }
\label{fig:freeenergy}
\end{figure}

Going from Figure~\ref{fig:lengthPD}a to Figure~\ref{fig:lengthPD}b involves two changes in block length. To examine their effects separately, we also consider the distributions $\{56,27,10,2\}$ and $\{56,28,11,2\}$ (Table~S3). Figure~\ref{fig:freeenergy} shows the free energies of the $\sigma$ and HCP phases relative to that of A15 as functions of $N_\mathrm B$ at $\chi=0.6$. Comparing the two panels in each row gives the effect of increasing the second-longest A block from 27 to 28 segments. Comparing the two panels in each column gives the effect of shortening the A block of the majority species from 11 to 10 segments.

The two changes, each involving a single segment, have quite different effects on the relative stability of the spherical phases. Increasing $N_{\mathrm A,1}$ from 27 to 28 has little effect on the free-energy curves. On the other hand, decreasing $N_{\mathrm A,2}$ from 11 to 10 shifts the crossing of the HCP and A15 free energies from $N_\mathrm B\approx32$ to $N_\mathrm B\approx23$ for either value of $N_{\mathrm A,1}$. The corresponding values of $\chi\avg{N_c}$ are approximately 27 and 21, respectively. Since the free energy of the $\sigma$ phase is lower near both crossings, these crossings do not correspond to equilibrium HCP--A15 phase transitions.

At $N_\mathrm B=26$, for example, the free energy of A15 is lower than that of HCP for $N_{\mathrm A,2}=11$ and higher for $N_{\mathrm A,2}=10$, irrespective of whether $N_{\mathrm A,1}=27$ or 28. It is instructive to compare the spatial distributions of the A segments in the A15 phase at this value of $N_\mathrm B$. Both the total A-segment density (Figure~S4) and the contribution from the majority species (Figure~S5) change more appreciably upon shortening the majority A block than upon lengthening the second-longest A block.

The majority species accounts for approximately 62\% of the chains, whereas the second-longest species accounts for only 18\% (Table~\ref{tab:dist}). Consequently, the two changes affect the mean A-block length by different amounts. On going from the reference distribution to the nearest-even distribution, $\avg{N_{\mathrm A,c}}$ decreases from 12.30 to 11.85, $\Dsp_{\mathrm{A}}$ increases from 1.46 to 1.55, and $\skw$ increases from 1.33 to 1.47. At fixed $f$, the change in the mean A-block length would require a decrease of only about 3.7\% in $N_\mathrm B$, much smaller than the relative shift of the HCP/A15 crossing. These results illustrate the importance of specifying the A-block length of the majority species accurately for short chains.

\section{Conclusions}

Our SCFT calculations show that the shape of the molecular weight distribution plays an important role in phase selection in disperse diblock copolymers. The effect of narrowing a block-length distribution depends on which chains are removed. Eliminating the longest 0.5\% of chains suppresses both Laves phases. Eliminating the shortest species instead expands the C14 and C15 regions, even though the resulting A-block dispersity is smaller still. Across the four population paths, the skewness correlates more consistently with Laves-phase formation than does the dispersity index. Neither quantity alone determines which lattice minimizes the free energy at a given composition. Even a one-segment change in the A-block length of the majority species can appreciably alter the relative free energies of competing spherical phases.

These results suggest a way to design the distribution of core-forming blocks for a target structure. To favor Laves phases, one could retain a small population of long A blocks while reducing the fraction of very short A blocks. Within the Laves region, the short-chain population offers a further means of adjusting the packing. For example, increasing this population at fixed block lengths in Figure~\ref{fig:NAc}d can shift the preferred lattice from C15 to C14 and eventually to close packing.

A direct experimental test would compare blends of narrowly distributed diblocks with a common B block, similar A-block dispersities, and different fractions of long and short A blocks. Mapping the packing sequence over comparable ranges of composition and segregation strength would test whether the more positively skewed distribution supports a wider Laves region. Measuring the block-length distribution is particularly important because the reference melt has a whole-chain dispersity index of only $\Dsp_{\rm chain}=1.032$ at $N_\mathrm B=34$, despite an A-block dispersity index of $\Dsp_{\mathrm{A}}=1.46$.

\begingroup\linespread{1.22}\selectfont\section*{Supporting Information}
The \hyperref[sec:supplement]{Supporting Information} following the references includes a comparison of freely jointed and Gaussian chains, A-block distributions, A15 density profiles, domain-volume variances, and moments of the discrete distributions.

\section*{Author Contributions}
C.T.L. developed the methods. C.T.L. and D.A.H. performed the calculations. A.-C.S. conceived and supervised the project. All authors contributed to writing the manuscript.

\section*{Acknowledgments}
This research was supported by the Natural Sciences and Engineering Research Council (NSERC) of Canada. Computations were enabled in part by the Digital Research Alliance of Canada (alliancecan.ca). During manuscript preparation, the authors used ChatGPT (OpenAI) to assist with drafting and editing the text, checking numerical consistency, and preparing plots from the authors' data and phase diagrams.

\section*{Conflict of Interest}
The authors declare no competing financial interest.

\par\endgroup\clearpage

\FloatBarrier

\clearpage
\begingroup
\linespread{1}\selectfont
\setlength{\parskip}{0pt plus 1pt}
\setcounter{figure}{0}
\setcounter{table}{0}
\setcounter{equation}{0}
\renewcommand{\thefigure}{S\arabic{figure}}
\renewcommand{\thetable}{S\arabic{table}}
\renewcommand{\theequation}{S\arabic{equation}}
\renewcommand{\theHfigure}{S.\arabic{figure}}
\renewcommand{\theHtable}{S.\arabic{table}}
\renewcommand{\theHequation}{S.\arabic{equation}}
\phantomsection\label{sec:supplement}
\pdfbookmark[0]{Supporting Information}{supplement}

\begin{center}
{\Large\bfseries Supporting Information\par}\vspace{0.4em}
{\large Shape Matters: Effects of Molecular Weight Distribution on Phase Selection in Disperse Diblock Copolymers\par}\vspace{0.4em}
Chi To Lai, Desiree Ayesha Harrison, and An-Chang Shi$^*$\par
{\small Department of Physics and Astronomy, McMaster University\\Hamilton, Ontario L8S 4M1, Canada\par
$^*$E-mail: shi@mcmaster.ca\par}
\end{center}

\section*{S1. Freely jointed versus Gaussian chains}
\begin{figure}[H]\centering
\includegraphics[width=0.425\textwidth]{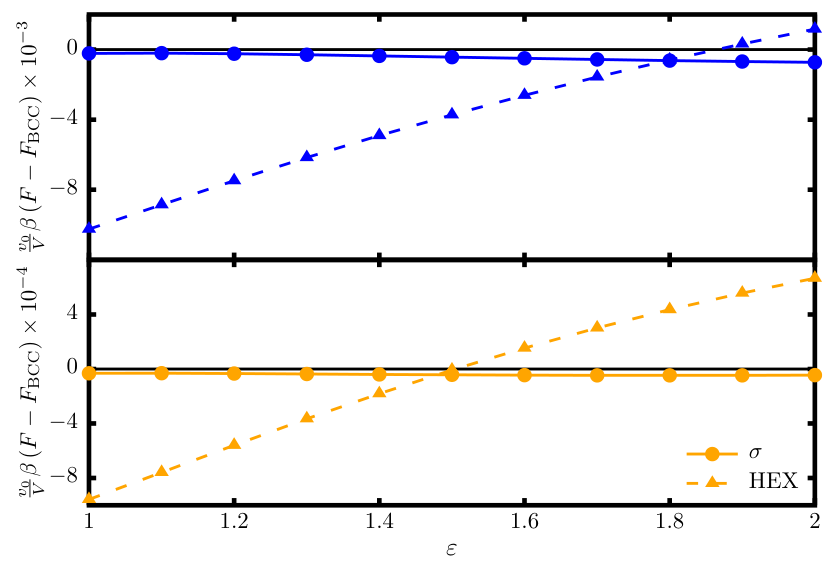}
\caption{Free energy density of HEX (dashed) and $\sigma$ (solid) relative to BCC as a function of $\varepsilon$ for monodisperse (top) Gaussian chains and (bottom) freely jointed chains at $f=0.25$, $\chi N=30$. The $\sigma$ phase becomes more stable than BCC at $\varepsilon\approx1.8$ (Gaussian) and $\varepsilon\approx1.5$ (FJC).}
\end{figure}
\begin{figure}[H]\centering
\includegraphics[width=0.425\textwidth]{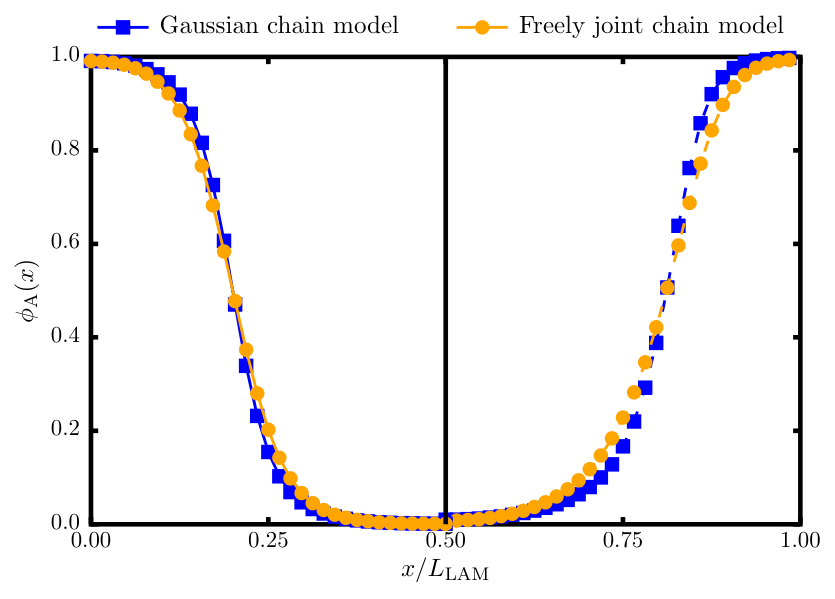}
\caption{A-volume fraction across one lamellar period at $\chi\avg{N_c}=30$ for Gaussian (blue) and freely jointed (orange) chains with $\varepsilon=1$ (left) and $\varepsilon=2$ (right). The FJC model exhibits a broader interface in this comparison; chain statistics and interaction range both differ.}
\end{figure}

\section*{S2. Distributions used in the FJC calculations}
\begin{figure}[H]\centering
\includegraphics[width=0.415\textwidth]{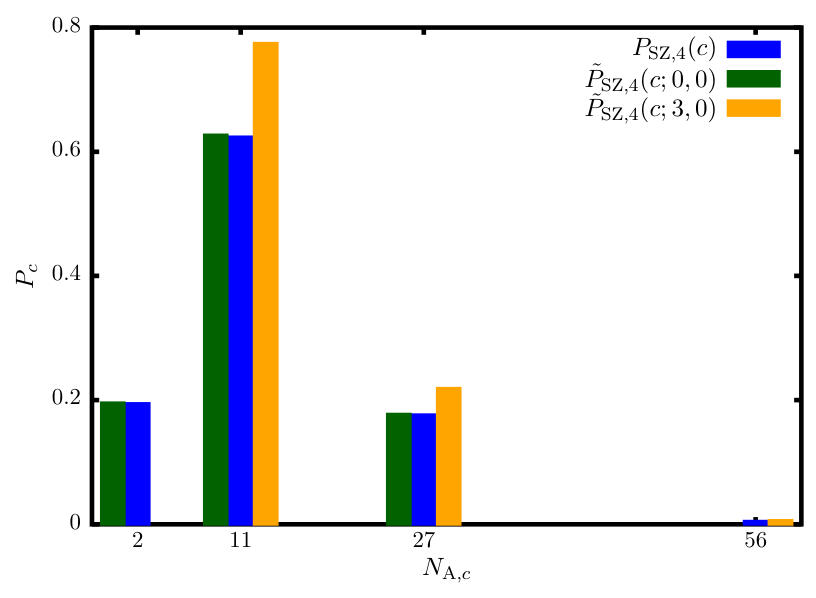}
\caption{Number fractions of the four species for $P_{\mathrm{SZ},4}(c)$ (blue), $\tilde P_{\mathrm{SZ},4}(c;0,0)$ (green), and $\tilde P_{\mathrm{SZ},4}(c;3,0)$ (yellow).}
\end{figure}
\begin{table}[H]\centering
\caption{Volume fractions $\phi_c=N_cP_c/\sum_{c'}N_{c'}P_{c'}$ of the four species at $N_\mathrm B=34$. The phase diagrams at fixed $P_c$ correspond to $N_\mathrm B$-dependent $\phi_c$.}
\begin{tabular}{lcccc}\toprule
$N_{\mathrm A,c}$ & 56 & 27 & 11 & 2\\\midrule
$P_{\mathrm{SZ},4}(c)$ & 0.00985 & 0.2324 & 0.6065 & 0.1513\\
$\tilde P_{\mathrm{SZ},4}(c;0,0)$ & 0 & 0.2347 & 0.6125 & 0.1528\\
$\tilde P_{\mathrm{SZ},4}(c;3,0)$ & 0.01160 & 0.2739 & 0.7145 & 0\\\bottomrule
\end{tabular}
\end{table}

The number fractions in Table~1 of the article are rounded for display. To reproduce Table~S1 and the moment calculations, normalize the weights
\[
(0.005066712,\;0.1764197,\;0.6239677,\;0.194546)
\]
by their sum before rescaling any population. For equal segment volumes, the longest species contributes $0.985\%$ of the polymer volume at $N_\mathrm B=34$ and $2.31\%$ of the A segments.

\clearpage\section*{S3. Sensitivity to the choice of integer A-block lengths}
The density profiles follow the panel order of Figure~11 of the main text, with the majority A-block length given first. In both figures $v_\mathrm A=v_\mathrm B$, $\varepsilon=2$, $N_\mathrm B=26$, and $\chi=0.6$.
\begin{figure}[H]\centering
\includegraphics[width=0.55\textwidth]{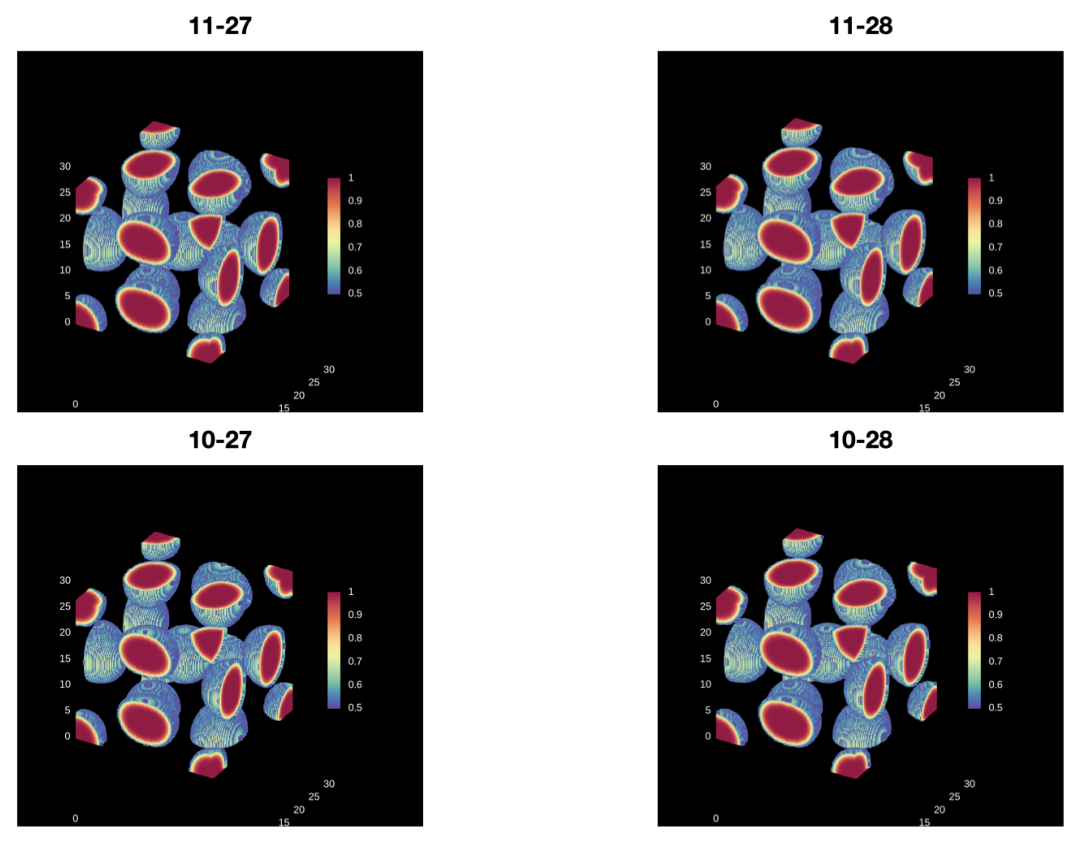}
\caption{Total A-segment density in the A15 phase for the four distributions in Figure~11.}\label{fig:totalA}
\end{figure}
\begin{figure}[H]\centering
\includegraphics[width=0.55\textwidth]{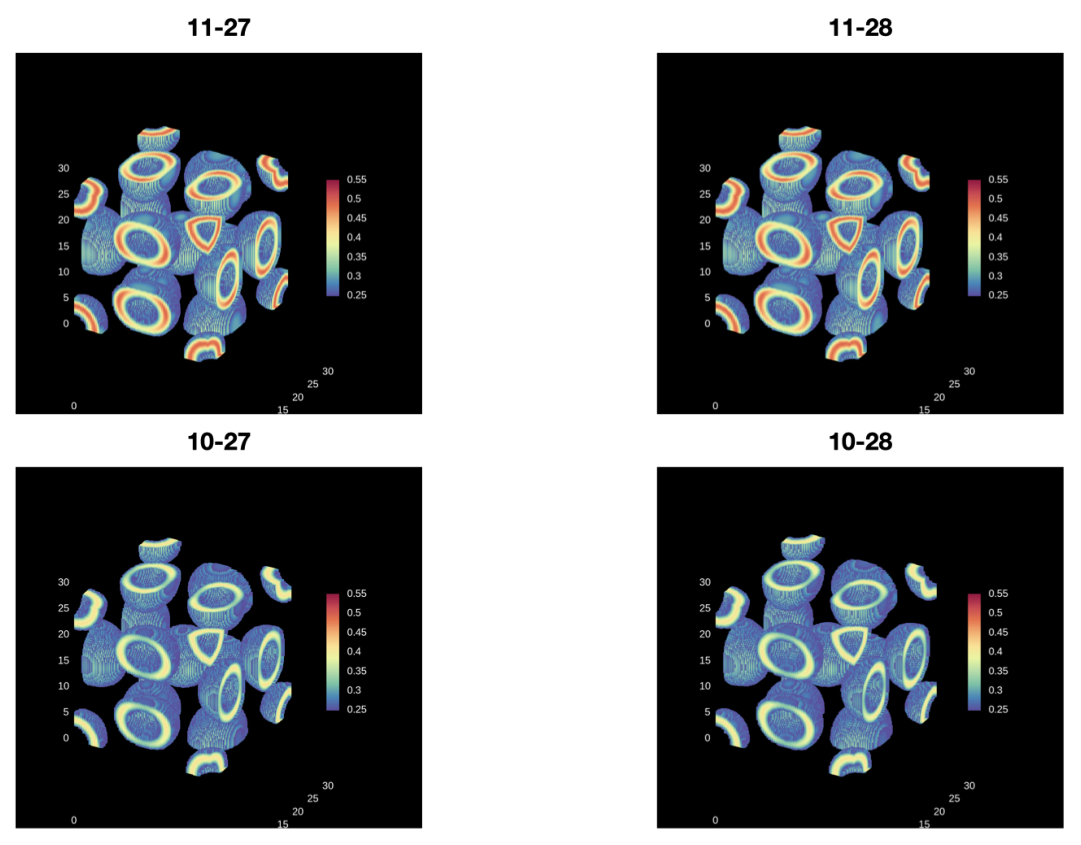}
\caption{Contribution of the majority species to the A-segment density in Figure~\ref{fig:totalA}.}
\end{figure}

\section*{S4. Domain-volume statistics for Figure 4}
\begin{table}[H]\centering
\caption{Reduced variance $\langle V^2\rangle/\langle V\rangle^2-1$ of the A-domain volumes for the reference distribution at $\varepsilon=2$ and $\chi\langle N_c\rangle=30$. Values are rounded to six decimal places for display.}
\begin{tabular}{ccccc}\toprule
$f$ & A15 & $\sigma$ & C14 & C15\\\midrule
0.202179 & 0.002638 & 0.010428 & 0.054907 & 0.055126\\
0.221252 & 0.004683 & 0.013830 & 0.061718 & 0.061542\\
0.239394 & 0.006888 & 0.017012 & 0.066782 & 0.066215\\
0.260887 & 0.009291 & 0.020157 & 0.070577 & 0.069466\\
0.279828 & 0.010903 & 0.022115 & 0.071993 & 0.070556\\
0.301866 & 0.012145 & 0.023457 & 0.072006 & 0.070268\\
0.318693 & 0.012714 & 0.023895 & 0.071059 & 0.068904\\
0.337614 & 0.013036 & 0.023996 & 0.069461 & 0.067269\\
0.359070 & 0.013131 & 0.023730 & 0.066703 & 0.064767\\
\bottomrule\end{tabular}
\end{table}
To reproduce Figure~4, plot each phase column against $f$ as separate points on linear axes with $0.19\leq f\leq0.37$ and ordinate limits of 0 and 0.08. The plotted values were obtained by subtracting unity from the normalized second moment in the original data files. Each row compares four structures at a common composition irrespective of their relative free energies.
\section*{S5. Moments of the discrete A-block distributions}
\begin{table}[H]\centering
\caption{Number-weighted moments for Figure~11, evaluated with the normalized weights of Section~S2. The outer A-block lengths are 56 and 2 in all four cases.}
\begin{tabular}{lccccc}\toprule
Assignment & $N_{\mathrm A,1}$ & $N_{\mathrm A,2}$ & $\langle N_{\mathrm A,c}\rangle$ & $\Dsp_{\mathrm{A}}$ & $\tilde{\mu}_3$\\\midrule
Reference & 27 & 11 & 12.30 & 1.46 & 1.33\\
Second-longest changed & 28 & 11 & 12.48 & 1.48 & 1.32\\
Nearest integer & 27 & 10 & 11.68 & 1.52 & 1.49\\
Nearest even integer & 28 & 10 & 11.85 & 1.55 & 1.47\\\bottomrule
\end{tabular}
\end{table}
At fixed $f$ and equal segment volumes, $N_{\mathrm B}=\langle N_{\mathrm A,c}\rangle(1-f)/f$. The fractional change in $N_{\mathrm B}$ from the first row to the last is therefore $11.85/12.30-1\approx-0.037$.

\clearpage
\endgroup
\end{document}